\documentclass[10pt]{article}

\usepackage[margin=0.70in]{geometry}
\usepackage[utf8]{inputenc}
\usepackage[T1]{fontenc}
\usepackage{graphicx}
\usepackage{xcolor}
\usepackage{booktabs}
\usepackage{amsmath}
\usepackage{amssymb}
\usepackage{amsfonts}
\usepackage{bm}
\usepackage{mathtools}
\usepackage{tabularx}
\usepackage{array}
\usepackage{multirow}
\usepackage{float}
\usepackage{caption}
\usepackage{subcaption}
\usepackage{url}
\usepackage{cite}
\definecolor{linkblue}{RGB}{0,102,204}
\usepackage[
    colorlinks=true,
    linkcolor=black,
    citecolor=black,
    urlcolor=linkblue
]{hyperref}

\usepackage{enumitem}
\usepackage{microtype}
\usepackage{textcomp}

\setlist{nosep,leftmargin=*}
\title{\textbf{Digital Twins for Manufacturing Machine Tools:\\
Architecture and Validation Principles}}

\author{
Abhishek Hanchate\textsuperscript{\textdagger}, Vaishnavi Garudkar\textsuperscript{\textdagger}, Alice Queiroz, \\
Pranav Sundar, and Satish T. S. Bukkapatnam*\\
\small Wm Michael Barnes '64 Department of Industrial and Systems Engineering\\
\small Texas A\&M University, College Station, TX, USA
}

\date{}

\begin{document}

\maketitle

\begin{abstract}
Digital twins (DTs) are increasingly used to support prediction, monitoring, optimization, and risk-aware decision-making in manufacturing. However, the term remains overloaded, and the evidence required to establish that a machine-level DT is credible for a consequential task is often left implicit. This paper develops a purpose-dependent architecture, derivation pathway, and validation framework for DTs of manufacturing machine tools. We first distinguish DTs from simulations, digital emulators, and digital shadows based on physical-asset linkage, automated information flow, state updating, and decision consequence. We then formulate a DT for a manufacturing machine tool as a cyber-physical system comprising the physical counterpart, sensing and integration, heterogeneous virtual representations, decision and control functions, uncertainty representation, and intended-use-specific credibility requirements. Practical derivation strategies for both closed- and open-architecture machine controllers are discussed before introducing four fidelity dimensions for validation: kinematic, electromechanical, structural-dynamic, and process--machine interaction fidelity. The framework is instantiated on an instrumented Langmuir Systems MR-1 computer numerical control (CNC) platform. Across six trajectory families, mean planar root-mean-square tracking errors range from approximately \(0.37\) to \(1.10\)~mm, with \(63\%\)--\(88\%\) of samples falling within \(0.10\)~mm. A modified application of the Fourier Maximum Modulus Test (FMMT), a function-level hypothesis test, to one steady-state kinematic run rejects the nominal DT but does not reject the feedback-corrected and nuisance-aligned DT. Electrical-current comparisons at four feed settings show agreement in the locations of one to three dominant spectral peaks, while amplitude, waveform, and broadband discrepancies remain, likely in part because the present DT does not yet represent the measured idle-condition current baseline. These results support an initial kinematic credibility claim and partial frequency-domain electromechanical evidence; structural-dynamic, process-coupled, cybersecurity, and adaptive-control claims remain outside the current credibility envelope.
\end{abstract}


\section{Introduction}

Manufacturing systems are under sustained pressure to become more adaptive, data-driven, productive, and resilient without compromising quality or safety \cite{tao2019,lu2020,nasem2024}. Physical experimentation remains indispensable, but repeated testing on production-relevant systems is expensive, slow, resource-intensive, and sometimes unsafe. These constraints are especially pronounced during process qualification, controller tuning, disturbance testing, cybersecurity evaluation, and exploration of large operating spaces. Digital twins (DTs) offer a complementary pathway by coupling computational representations with a specific physical counterpart and using this coupling to support observation, prediction, decision-making, and system improvement \cite{grieves2016,glaessgen2012,iso23247,nasem2024}.

\begin{figure}[t]
    \centering
    \includegraphics[width=\columnwidth]{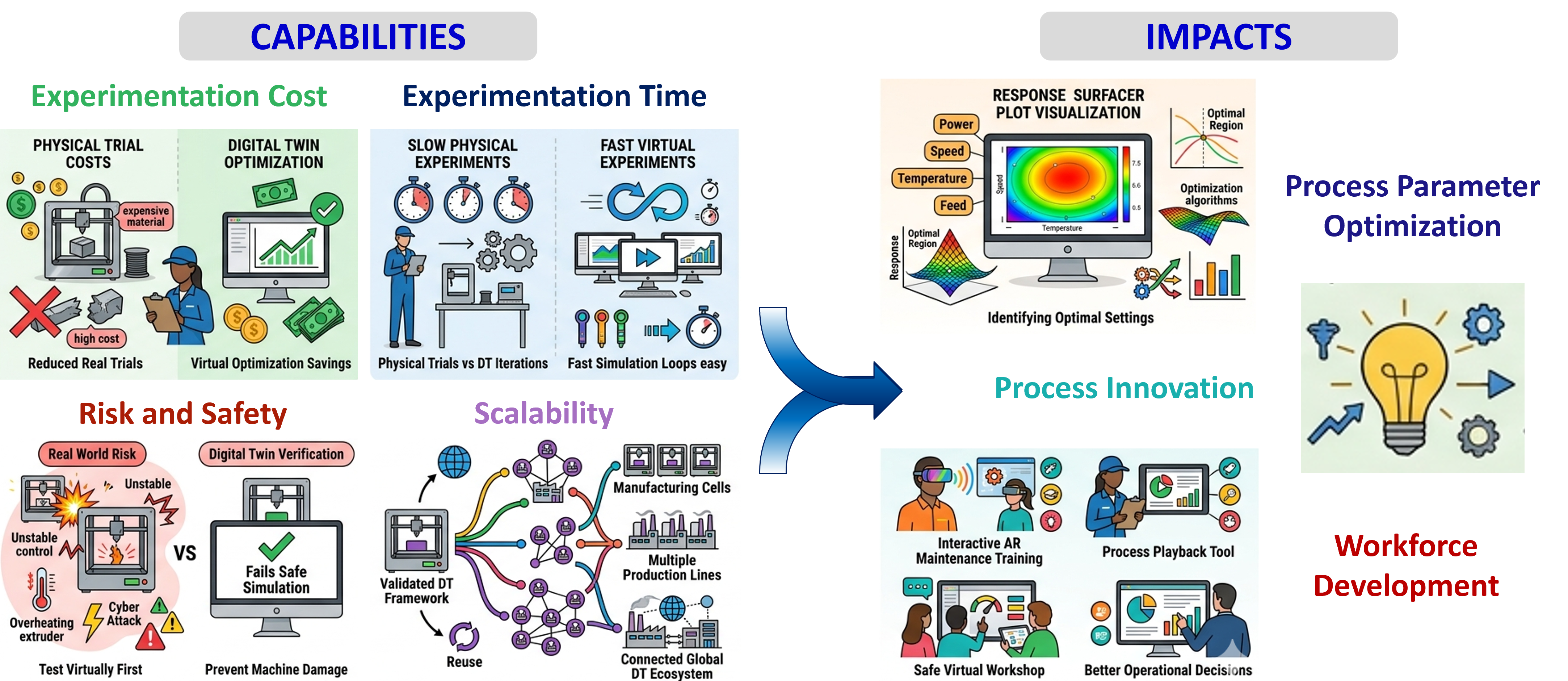}
    \caption{Representative digital-twin capabilities and their anticipated impacts on manufacturing decisions and operations.}
    \label{fig1}
\end{figure}

In manufacturing, DT-enabled workflows can reduce the number of uninformative physical trials, accelerate virtual commissioning and process exploration, improve condition and quality monitoring, and support increasingly adaptive decisions \cite{shao2020,lu2020,wang2022smip,hanchate2023xai}. The potential impact spans cost, experimental risk, iteration speed, and scalability, as summarized in Fig.~\ref{fig1}. These benefits are not automatic, however. They depend on whether the DT has the right scope, receives sufficiently reliable information from the physical system, represents the relevant mechanisms, and has been validated for the decision it is intended to support.

A central difficulty is that \emph{digital twin} is used inconsistently across research and industrial communities \cite{kritzinger2018,jones2020,boyes2022}. The term may describe a lifecycle-linked information model, a synchronized simulator, a data dashboard, a digital shadow, a learned surrogate, or a bidirectionally connected decision system. This ambiguity is not merely terminological. It affects architecture, interoperability, validation, and the legitimacy of claims made for monitoring, control, cybersecurity, or autonomy. A visually convincing model may be adequate for training but inadequate for precision control. A model that reproduces nominal toolpaths may still fail to capture drive dynamics, structural vibration, or process-induced loads. A synchronized model may also be unsafe for closed-loop use if its uncertainty and failure modes are not characterized.

These concerns are particularly acute for manufacturing machine tools such as computer numerical control (CNC) machines and related automated machining cells. Their behavior emerges from a chain of digital instructions, interpolation and control logic, electrical actuation, mechanical transmission, structural dynamics, sensing, and process engagement. Closed-architecture machine tool controllers further limit direct access to internal dynamics, motivating learned digital emulators and data-efficient system interrogation \cite{tiwari2023,hanchate2024}. Connectivity also creates cyber-physical threat pathways: manipulated commands, controller logic, or sensor signals can propagate into motion errors, abnormal loads, vibration changes, and defective parts \cite{mahesh2021,aftabi2025dynamark}.

Existing standards, reviews, and credibility studies provide important foundations for DT definitions, manufacturing architectures, and verification, validation, and uncertainty quantification (VVUQ) \cite{iso23247,shao2020,shao2023credibility,nasem2024}. A remaining need is a machine-centric framework that jointly answers four questions: \emph{what constitutes the DT system}, \emph{how the DT is derived from accessible machine information}, \emph{which fidelity dimensions matter for the intended decision}, and \emph{what evidence bounds the claims that can be made}. This paper addresses that need through five contributions:
\begin{enumerate}
    \item a synthesis that distinguishes simulations, emulators, digital shadows, and DTs using asset linkage, automated information flow, state updating, and decision consequence;
    \item a formal architecture for DTs of manufacturing machine tools that treats sensing, integration, heterogeneous models, uncertainty, validation, and decision feedback as parts of one cyber-physical system;
    \item a derivation perspective that connects structured emulator identification for closed controllers with state-updated open-architecture implementations and data-efficient physical interrogation;
    \item a purpose-dependent validation framework organized around kinematic, electromechanical, structural-dynamic, and process--machine interaction fidelity, including an application-specific modification of FMMT for steady-state kinematic comparison \cite{li2026fmmt}; and
    \item an MR-1 CNC case study with kinematic validation results, frequency-domain motor-current evidence, and an explicit credibility envelope.
\end{enumerate}

The paper therefore does not equate the presence of a digital model with a validated DT. Its central argument is that a manufacturing DT should be described by its intended use and supported by a traceable body of evidence commensurate with the consequence of that use.

\section{Digital-Twin Foundations and Manufacturing Context}

\subsection{Definitions and standards}

The conceptual roots of the DT are commonly traced to Grieves' product-lifecycle perspective, which linked a physical product to a virtual informational representation throughout its lifecycle \cite{grieves2016}. NASA subsequently popularized a high-fidelity, data-connected interpretation in which multiphysics and multiscale models are integrated with vehicle history and sensor information to mirror and predict the state of a specific physical system \cite{glaessgen2012}. Later definitions broadened the concept beyond aerospace and placed greater emphasis on synchronization, updating, decision support, and lifecycle continuity.

Across these viewpoints, three elements recur: a physical counterpart, one or more virtual information constructs or computational models, and information exchange that maintains a meaningful relationship between the two. The National Academies emphasizes a set of virtual information constructs that mimics the structure, context, and behavior of a physical or other real-world counterpart, together with feedback flows that enable updating and decisions \cite{nasem2024}. ISO 23247 defines a manufacturing DT as a fit-for-purpose digital representation of an observable manufacturing element with synchronization between the element and its digital representation \cite{iso23247}. NIST similarly emphasizes problem formulation, data management, model development, validation, uncertainty, and actionable recommendations \cite{nist2024,shao2024}.

The phrase \emph{fit for purpose} is essential. A DT is not made credible by maximizing every possible form of fidelity. It is made credible by representing the aspects of the physical counterpart that materially affect a defined decision and by demonstrating, with appropriate evidence, that the resulting errors and uncertainties are acceptable for that decision \cite{shao2020,shao2023credibility}. ISO 23247-based implementations also show that manufacturing DTs must coexist with changing assets, information systems, and lifecycle data rather than operate as isolated models \cite{wallner2023}.

\subsection{Simulation, emulator, digital shadow, and digital twin}

\begin{figure}[t]
    \centering
    \includegraphics[width=0.80\columnwidth]{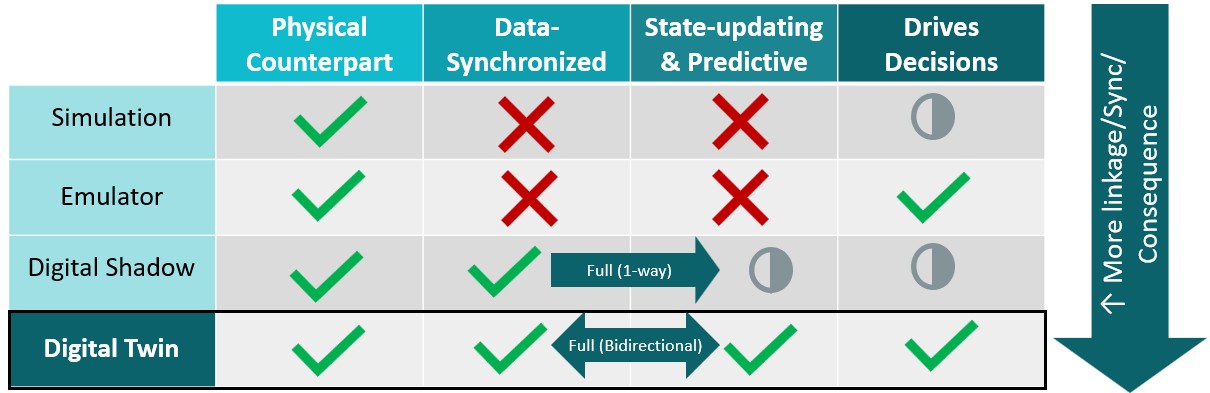}
    \caption{Conceptual distinction among simulations, digital emulators, digital shadows, and digital twins based on linkage, information flow, updating, and decision consequence.}
    \label{fig3}
\end{figure}

The literature uses several neighboring constructs that should not be treated as interchangeable \cite{negri2017,kritzinger2018,jones2020}. A \emph{simulation} reproduces selected system behavior under modeled assumptions but need not be connected to a specific physical asset. A \emph{digital emulator} reproduces salient input--output dynamics well enough to stand in for a physical system or controller during testing; it may be learned from physical interrogation, yet it need not remain continuously synchronized with the asset \cite{tiwari2023}. A \emph{digital shadow} is automatically updated from the physical system, but the information flow is predominantly physical-to-virtual. A \emph{digital twin}, in the stronger sense adopted here, combines asset-specific linkage, automated updating, predictive or inferential capability, and a virtual-to-physical decision pathway whose consequence may range from an operator recommendation to automated control. Figure~\ref{fig3} organizes these constructs by increasing physical linkage, automated synchronization, state updating, and decision consequence. The figure is intended to clarify system boundaries rather than rank the intrinsic quality of the underlying models.

These categories are not a simple ranking of model quality. An emulator can be highly accurate for a controller-testing task, and a digital shadow can be valuable for monitoring. The distinction instead clarifies the system boundary and the claims being made. A surrogate model is similarly not a separate DT class; it is one possible component of the virtual representation. A practical DT may combine geometry, first-principles models, reduced-order models, learned surrogates, controller approximations, data assimilation, and uncertainty models.

\subsection{Manufacturing scope and open gaps}

\begin{figure}[t]
    \centering
    \includegraphics[width=0.80\columnwidth]{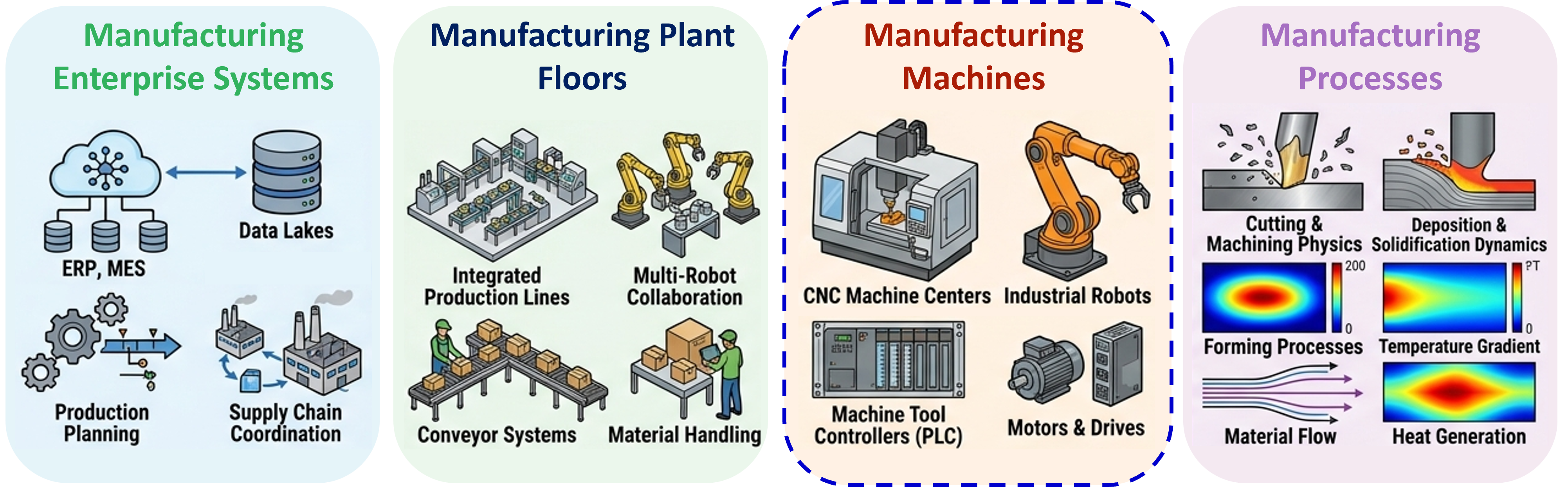}
    \caption{Representative levels of digital-twin deployment in manufacturing, from enterprise decisions to machine and process execution.}
    \label{fig5}
\end{figure}

Manufacturing DTs may operate at enterprise, plant-floor, workcell, machine, process, or product levels \cite{tao2019,lu2020}. Enterprise-level twins support planning, supply-chain, and resource decisions. Plant-floor and workcell twins represent production flow, logistics, and supervisory interactions. Process twins focus on material transformation, heat, force, defect evolution, or quality formation. Machine twins focus on the path from command and control through actuation, motion, structural response, sensing, and process engagement. Figure~\ref{fig5} situates these levels within a manufacturing hierarchy. The present paper focuses on the machine-tool level while retaining process interaction as one required fidelity dimension when the intended use depends on material engagement or part quality.

\begin{figure}[t]
    \centering
    \includegraphics[width=0.88\columnwidth]{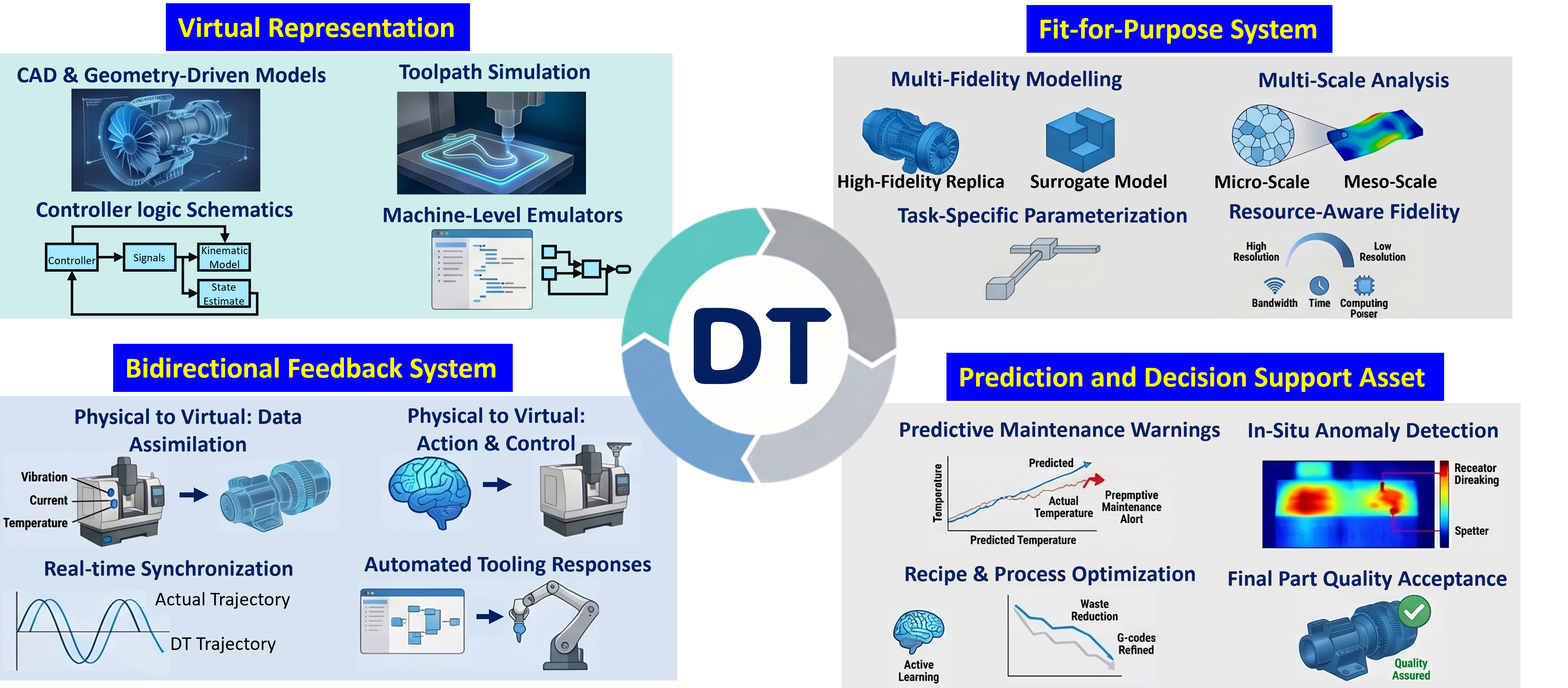}
    \caption{Purpose, fidelity, and decision consequence jointly determine the appropriate scope and credibility requirements of a digital twin.}
    \label{fig2}
\end{figure}

The scope of a DT can be interpreted in a purpose--fidelity--decision space, as illustrated in Fig.~\ref{fig2}. Purpose specifies why the DT exists; fidelity specifies which aspects of reality must be represented and at what resolution; and decision task specifies the consequence of using the DT output. A model used for visualization can tolerate simplifications that would be unacceptable in a model used to modify machine commands. The same physical asset may therefore support multiple DT configurations, each with a different evidence requirement.

\begin{figure}[t]
    \centering
    \includegraphics[width=0.62\columnwidth]{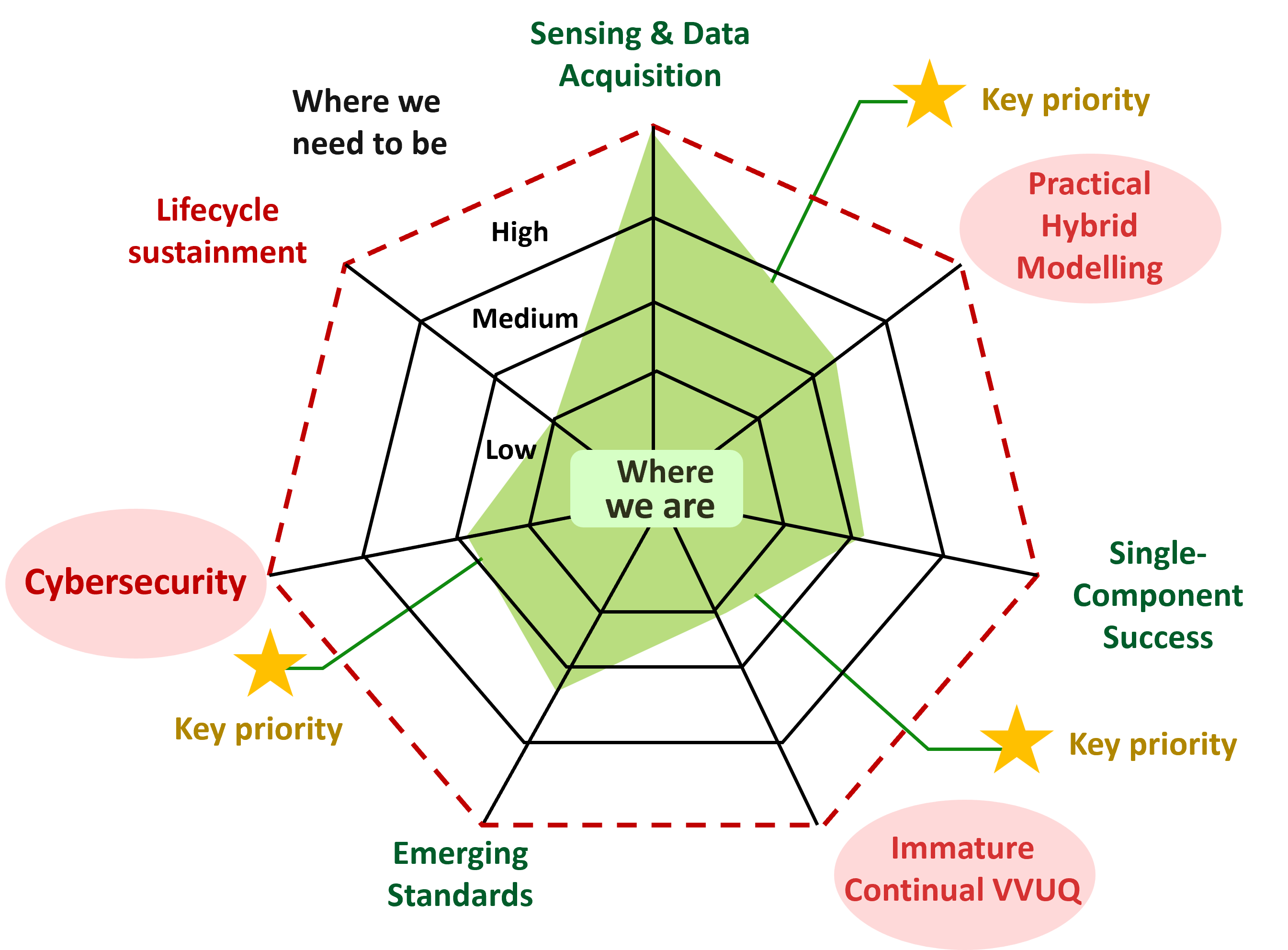}
    \caption{Representative advances and unresolved gaps in manufacturing digital twins, including hybrid modeling, VVUQ, interoperability, lifecycle sustainment, and cybersecurity.}
    \label{fig4}
\end{figure}

Important gaps remain in hybrid modeling, scalable updating, interoperability, lifecycle sustainment, VVUQ, and cybersecurity-aware deployment \cite{fuller2020,jones2020,boyes2022,nasem2024}. These gaps are amplified in manufacturing by heterogeneous legacy equipment, proprietary controllers, partial observability, sensor and communication uncertainty, and process-dependent machine behavior. Figure~\ref{fig4} summarizes the resulting imbalance: sensing and single-component demonstrations are comparatively mature, whereas continual VVUQ, lifecycle sustainment, and cybersecurity-aware operation remain less developed. This gap motivates the intended-use-specific credibility formulation adopted in this paper.

\section{Architecture for Digital Twins of Manufacturing Machine Tools}

\subsection{Why machine-centric twins require special treatment}

A manufacturing machine is not merely an asset with telemetry. Its observed behavior is generated by coupled layers: digital instructions, interpolation and control, drive electronics, motors and mechanical transmission, structural compliance, sensing, and process loads. Correctness at one layer does not establish correctness at another. Geometric agreement does not guarantee correct motor-current behavior, dynamic lag, resonance, or process response. Likewise, a DT that reproduces nominal motion may still be unsuitable for cybersecurity analysis if it does not reproduce how command or sensing anomalies propagate through the machine.

\subsection{Four-part architecture}

\begin{figure}[t]
    \centering
    \includegraphics[width=0.90\columnwidth]{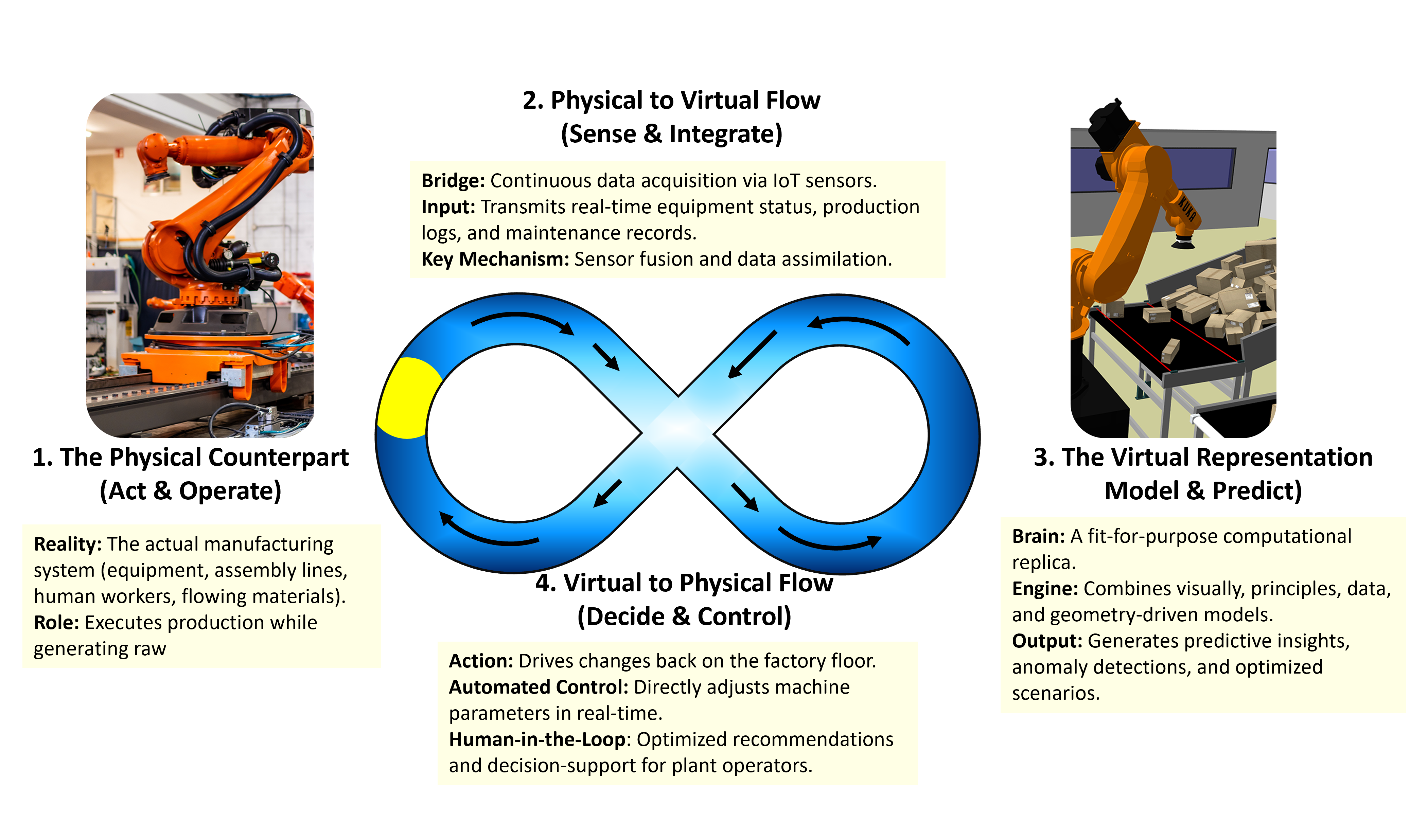}
    \caption{Proposed four-part architecture for a digital twin of a manufacturing machine tool, with uncertainty and credibility evidence spanning the complete information and decision loop.}
    \label{fig7}
\end{figure}

We organize the DT around four functional elements, which are connected through the information and decision loop shown in Fig.~\ref{fig7}:
\begin{enumerate}
    \item \textbf{Physical counterpart---act and operate:} the specific machine, controller, actuators, mechanical structure, sensors, workpiece, tooling, and relevant process environment.
    \item \textbf{Physical-to-virtual flow---sense and integrate:} sensing, communication, timestamping, registration, filtering, fusion, data quality assessment, state estimation, and data assimilation.
    \item \textbf{Virtual representation---model and predict:} geometric, kinematic, electromechanical, structural, process, cyber, reduced-order, surrogate, and uncertainty models.
    \item \textbf{Virtual-to-physical flow---decide and intervene:} visualization, alarms, diagnosis, recommendations, parameter updates, supervisory actions, or automated control.
\end{enumerate}

As Fig.~\ref{fig7} emphasizes, uncertainty representation and credibility evidence span all four elements rather than residing only in the virtual model. This architecture is therefore broader than a simulator: it treats the DT as a system of systems in which sensing, synchronization, model updating, inference, uncertainty, decision logic, and feedback must be designed and assessed together.

\subsection{Formalism}

For intended use \(q\), define a machine-tool DT as
\begin{equation}
\mathcal{D}_{q}
=
\left(
\mathcal{P},
\mathcal{S},
\mathcal{I},
\mathcal{V},
\mathcal{C},
\mathcal{U},
\mathcal{R}_{q}
\right),
\label{eq:dt-tuple}
\end{equation}
where \(\mathcal{P}\) is the physical machine--process counterpart; \(\mathcal{S}\) is sensing and acquisition; \(\mathcal{I}\) is synchronization, registration, fusion, and state estimation; \(\mathcal{V}\) is the virtual representation; \(\mathcal{C}\) is the decision or control layer; \(\mathcal{U}\) represents uncertainty and update mechanisms; and \(\mathcal{R}_{q}\) is the intended-use-specific body of verification, validation, and credibility requirements.

A generic physical-to-virtual update can be expressed as
\begin{align}
\mathbf{y}_{t} &= h(\mathbf{x}_{t})+\boldsymbol{\epsilon}_{t}, \label{eq:measurement}\\
\widehat{\mathbf{x}}_{t} &=
\mathcal{I}\!\left(
\widehat{\mathbf{x}}_{t-1},
\mathbf{y}_{t},
\mathbf{u}_{t}
\right), \label{eq:state-update}
\end{align}
where \(\mathbf{x}_{t}\) is the physical state, \(\mathbf{y}_{t}\) is the measured information, \(\mathbf{u}_{t}\) is the command or operating input, and \(\boldsymbol{\epsilon}_{t}\) includes sensing, communication, synchronization, and preprocessing errors. The virtual representation then provides predictions and associated uncertainty,
\begin{equation}
\left(
\widehat{\mathbf{z}}_{t+\tau},
\widehat{\boldsymbol{\Sigma}}_{t+\tau}
\right)
=
\mathcal{V}\!\left(
\widehat{\mathbf{x}}_{t},
\mathbf{u}_{t:t+\tau}
\right),
\label{eq:prediction}
\end{equation}
and the decision layer maps these quantities to an action or recommendation,
\begin{equation}
\mathbf{a}_{t}
=
\mathcal{C}\!\left(
\widehat{\mathbf{x}}_{t},
\widehat{\mathbf{z}}_{t+\tau},
\widehat{\boldsymbol{\Sigma}}_{t+\tau};q
\right).
\label{eq:decision}
\end{equation}

For a machine-level DT, the virtual representation may be decomposed as
\begin{equation}
\mathcal{V}
=
\left(
\mathcal{V}_{\mathrm{kin}},
\mathcal{V}_{\mathrm{em}},
\mathcal{V}_{\mathrm{dyn}},
\mathcal{V}_{\mathrm{proc}},
\mathcal{V}_{\mathrm{cyber}}
\right),
\label{eq:virtual-layers}
\end{equation}
corresponding to kinematic, electromechanical, structural-dynamic, process-interaction, and cyber-state models. Not every intended use requires each component at equal fidelity. Cybersecurity is treated as a cross-cutting property of the architecture and intended-use argument rather than as a fifth physical fidelity dimension.

Let \(m_{j}\) denote a validation metric and \(\mathcal{A}_{j,q}\) its acceptance region for intended use \(q\). The DT is credible only within the claim set supported by
\begin{equation}
\Gamma_{q}
=
\bigcap_{j=1}^{J_q}
\left\{
m_j \in \mathcal{A}_{j,q}
\right\}.
\label{eq:credibility}
\end{equation}
Equation~\eqref{eq:credibility} emphasizes that credibility is conditional, metric-specific, and use-specific rather than a permanent binary property of the DT.

\subsection{Cybersecurity-aware interpretation}

For connected manufacturing machine tools, cybersecurity is an endogenous architectural concern. A manipulated command stream can alter controller output; changed actuation can alter motion and dynamic response; and those changes can affect product quality or machine safety \cite{mahesh2021}. A security-aware DT should therefore represent both nominal behavior and the pathways by which faults or adversarial interventions propagate across cyber and physical layers. Potential uses include offline attack rehearsal, consistency checking among commanded and observed states, anomaly diagnosis, watermark-based detection, and evaluation of mitigation policies \cite{aftabi2025dynamark}. These uses require separate evidence; a DT validated only under nominal operation should not be presumed credible under attack.

\section{Deriving Digital Twins for Manufacturing Machine Tools}

\subsection{Closed-architecture controllers}

\begin{figure}[t]
    \centering
    \includegraphics[width=0.80\columnwidth]{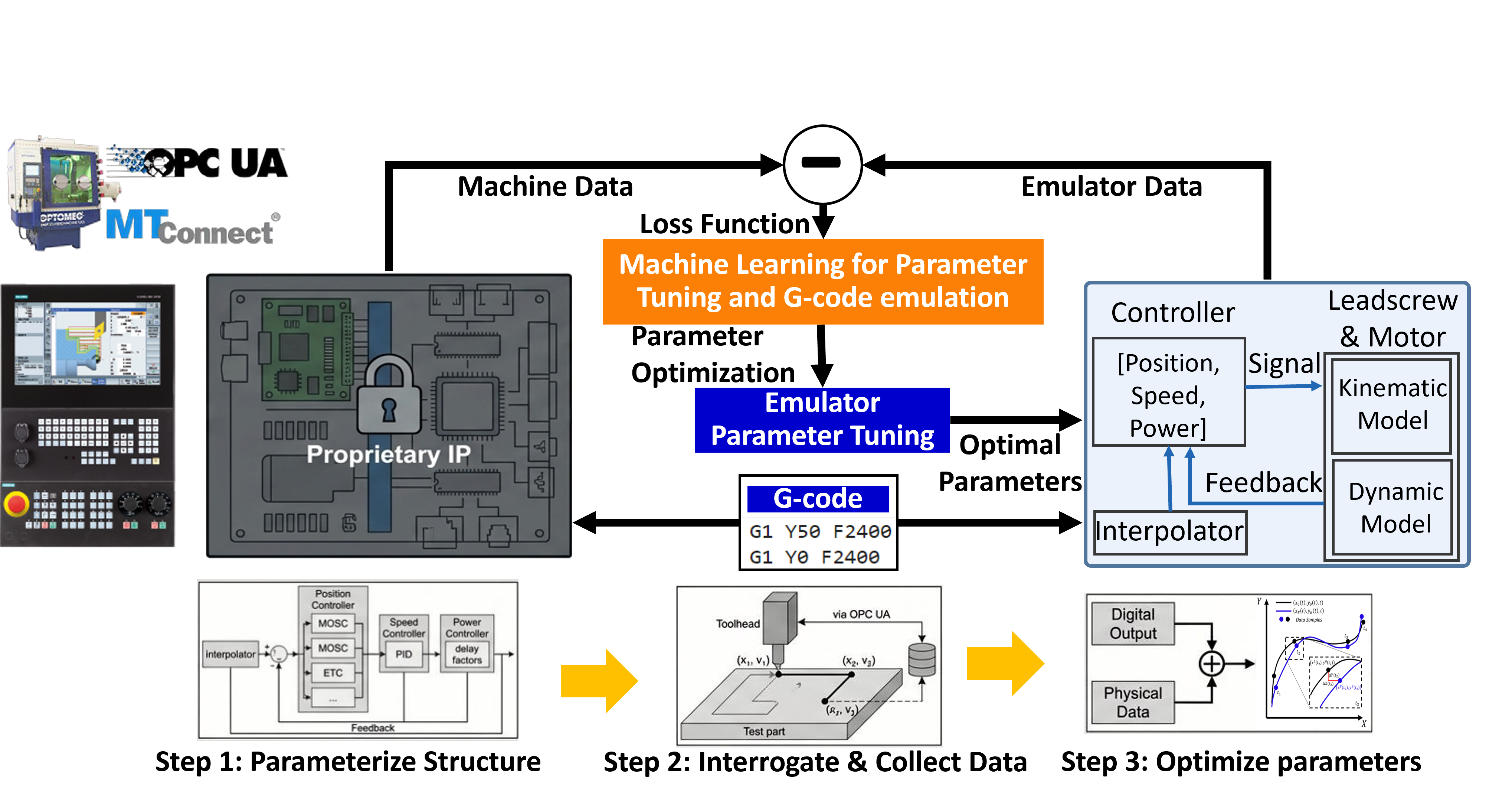}
    \caption{Deriving a digital emulator for a closed-architecture machine tool controller through structured interrogation and parameter identification.}
    \label{fig14}
\end{figure}

Many industrial controllers are proprietary and expose only limited internal information. One practical strategy is to derive a structured digital emulator by combining prior knowledge of controller architecture with machine interrogation and data-driven parameter estimation. Tiwari \emph{et al.} parameterized a low-dimensional machine-tool-controller structure, excited the physical controller using G-code trajectories, and tuned the emulator against observed responses \cite{tiwari2023}. This approach retains interpretable structural assumptions while accommodating the opacity of the proprietary controller. Figure~\ref{fig14} depicts this sequence from structural parameterization and physical interrogation to loss-based parameter optimization. The resulting emulator captures controller behavior that is otherwise inaccessible through the proprietary implementation.

Such an emulator is not automatically a complete DT. It becomes a DT component when it is linked to the specific physical controller, updated or calibrated using physical information, embedded in a larger sensing and decision architecture, and validated for its intended use. Nevertheless, controller emulation is an important enabling step for offline testing of control, quality, and cybersecurity methods.

\subsection{Data-efficient development through active learning}

\begin{figure}[t]
    \centering
    \includegraphics[width=0.70\columnwidth]{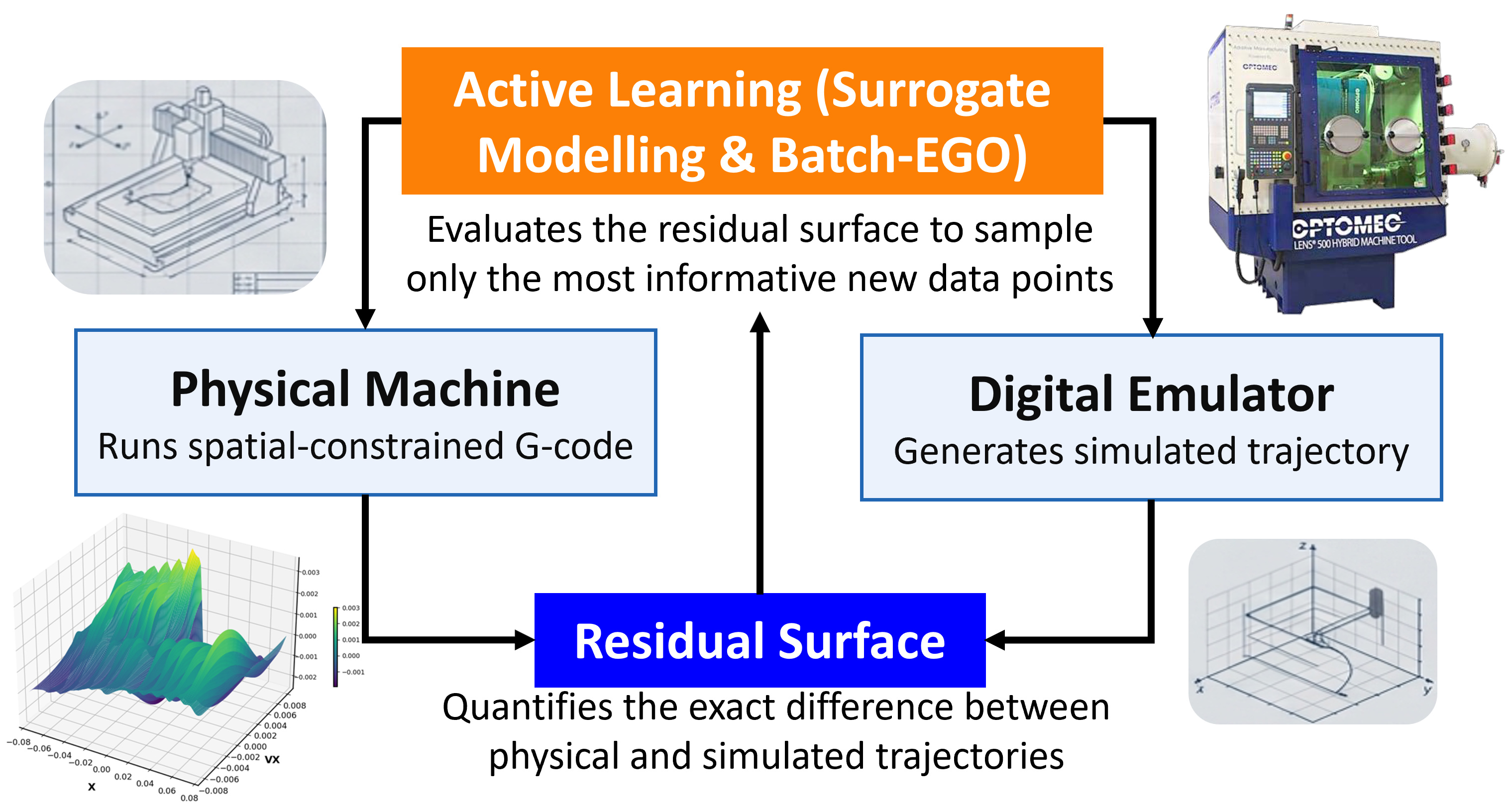}
    \caption{Data-efficient development of machine-controller digital twins through residual-informed active learning and G-code generation.}
    \label{fig15}
\end{figure}

High-quality physical data are expensive, and uniform sampling can waste machine time in uninformative regions. Hanchate \emph{et al.} proposed BatchEGO and BatchEGO Interm to generate G-code experiments recursively for creating and maintaining machine-controller DTs \cite{hanchate2024}. The methods use active learning and Bayesian optimization to select informative trajectories while respecting machine-space constraints. This work motivates a broader view in which DT development is itself a sequential decision problem: the current model identifies where new physical evidence has the greatest expected value. As illustrated in Fig.~\ref{fig15}, the residual between physical and simulated trajectories is modeled as an information surface, and new G-code experiments are selected where they are expected to reduce uncertainty or reveal model discrepancy most efficiently.

\section{MR-1 CNC Cyber-Physical Digital-Twin Implementation}

\subsection{Platform, architecture, and intended use}

\begin{figure}[t]
    \centering
    \includegraphics[width=0.98\textwidth]{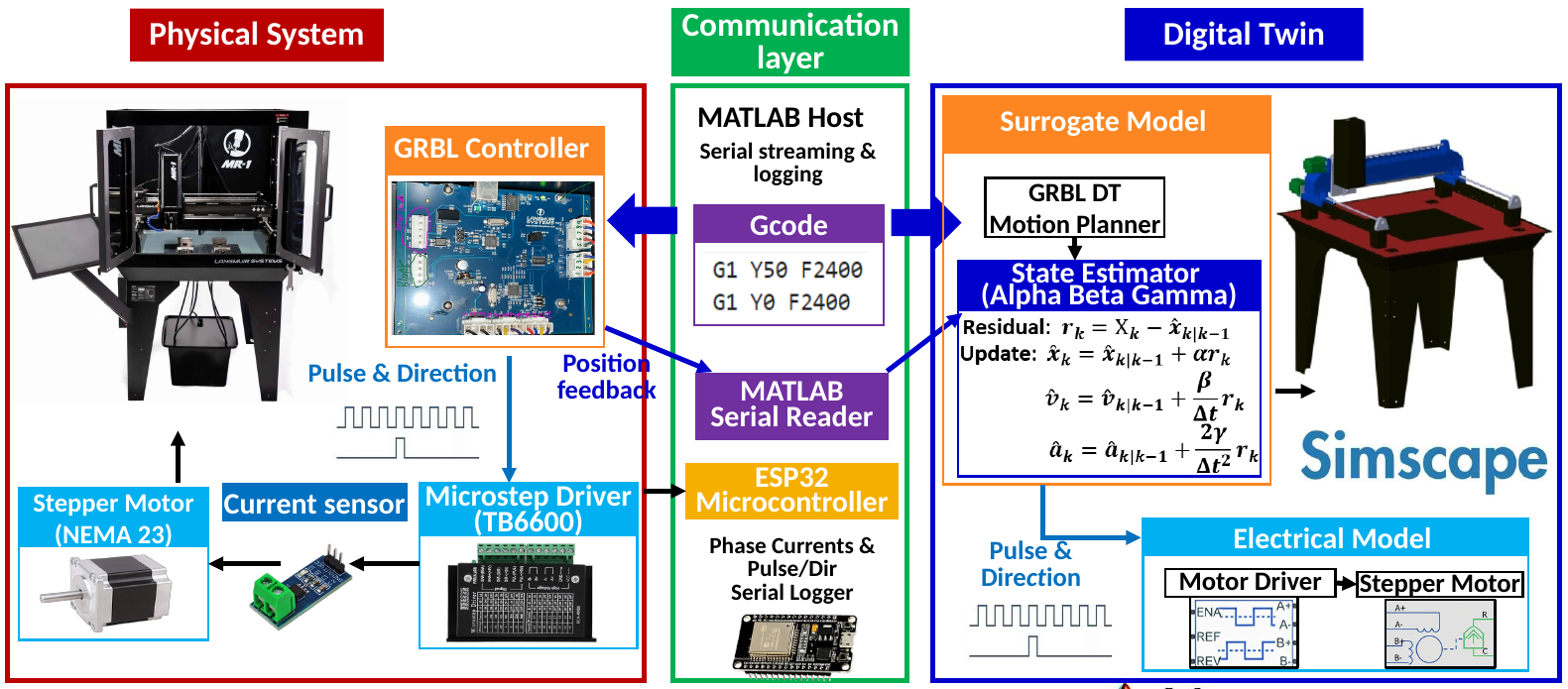}
    \caption{MR-1 cyber-physical DT implementation, including the physical machine, communication and sensing layer, GRBL-based motion surrogate, feedback state estimator, Simscape representation, and electrical model.}
    \label{fig:mr1-architecture}
\end{figure}

The case study uses an instrumented Langmuir Systems MR-1 CNC platform to instantiate the proposed architecture. The physical system contains the GRBL-based controller, pulse/direction interface, microstep drivers, NEMA 23 stepper motors, mechanical axes, and current sensing. A MATLAB-based communication layer streams G-code, machine position feedback, pulse/direction information, and two-phase motor-current measurements. The virtual system contains a GRBL-based DT motion planner, an \(\alpha\)--\(\beta\)--\(\gamma\) state estimator, a Simscape machine representation, and an electrical motor-driver and stepper-motor model. Figure~\ref{fig:mr1-architecture} summarizes the implemented information flow.

The immediate intended use is offline model comparison and progressive credibility assessment. Cyberattack analysis and DT-guided command adaptation remain motivating future uses, not capabilities established by the present results. This distinction is important because a model suitable for visualization or trajectory comparison may not be sufficiently representative for anomaly detection or closed-loop intervention.

\subsection{State updating and synchronization}

For each measured axis, the nominal GRBL motion planner provides the one-step-ahead position, velocity, and acceleration estimates \(\hat{x}_{k|k-1}\), \(\hat{v}_{k|k-1}\), and \(\hat{a}_{k|k-1}\). Given machine position feedback \(x_k\), the residual is
\begin{equation}
r_k=x_k-\hat{x}_{k|k-1}.
\label{eq:abg-residual}
\end{equation}
The state-updated trajectory is obtained with an \(\alpha\)--\(\beta\)--\(\gamma\) correction,
\begin{align}
\hat{x}_{k} &= \hat{x}_{k|k-1}+\alpha r_k,\\
\hat{v}_{k} &= \hat{v}_{k|k-1}+\frac{\beta}{\Delta t}r_k,\\
\hat{a}_{k} &= \hat{a}_{k|k-1}+\frac{2\gamma}{\Delta t^2}r_k,
\label{eq:abg-update}
\end{align}
where \(\Delta t\) is the interval between machine-feedback updates. This feedback correction is part of the physical-to-virtual synchronization mechanism. It should be distinguished from nuisance alignment used only for validation, such as estimating a small constant time shift or position offset before comparing two records.

\subsection{Experimental evidence streams}

Kinematic evidence is collected for six planar trajectory families: square, uniform step, variable-feedrate step, diamond, circle, and zigzag. Physical and DT positions are transformed to a common coordinate frame and evaluated using repeated-run aggregate metrics. A steady-motion segment from the \(Y\)-axis record is additionally used for the modified FMMT demonstration.

Electromechanical evidence is based on the two measured motor phases and the corresponding electrical-model outputs. The current records are examined in the time domain, through a two-phase root-mean-square signal, and using Welch power spectral density (PSD) estimates at feed settings F200, F700, F1200, and F1500. The present comparison is restricted to electrical current; it does not establish complete electromechanical fidelity of the controller, driver, motor, transmission, and mechanical load.

\section{Purpose-Dependent Validation Framework and Methods}

\subsection{Validation as an intended-use argument}

DT validation should not be framed as a generic statement that a twin is ``accurate.'' The required evidence depends on the decision. Educational visualization, offline what-if analysis, predictive maintenance, attack detection, and closed-loop control carry different consequences and therefore require different acceptance thresholds, uncertainty treatment, operating-condition coverage, and failure analysis \cite{oberkampf2010,asme2018vv40,shao2023credibility}. Validation is thus an argument that the DT is sufficiently representative for a declared use within a declared domain.

\subsection{Four fidelity dimensions}

\begin{figure}[t]
    \centering
    \includegraphics[width=0.95\textwidth]{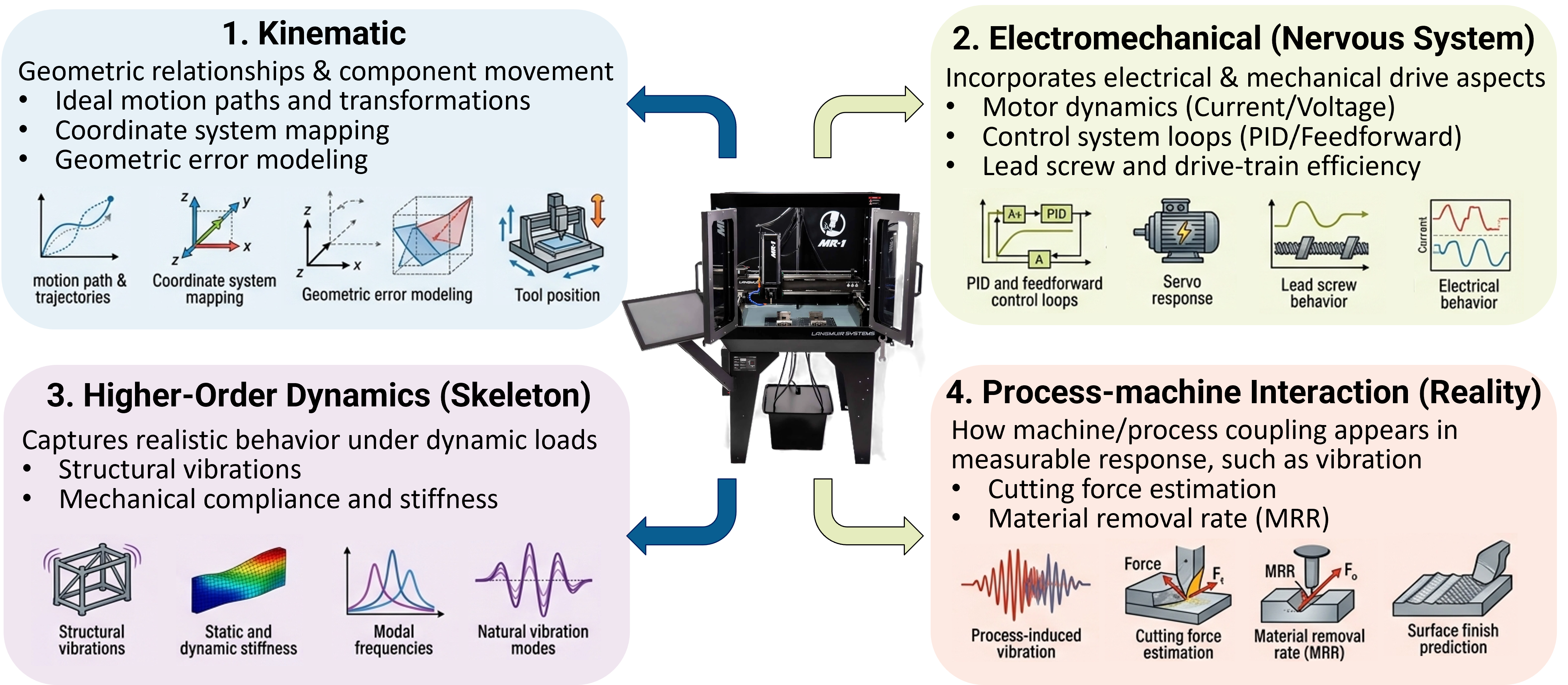}
    \caption{Purpose-dependent validation framework spanning kinematic, electromechanical, structural-dynamic, and process--machine interaction fidelity.}
    \label{fig6}
\end{figure}

For manufacturing machine tools, four fidelity dimensions provide a practical validation decomposition. Figure~\ref{fig6} presents their physical interpretation, while Table~\ref{tab:fidelity} links each dimension to observables, representative evidence, and decision relevance. They are not universally mandatory at equal depth; rather, the intended use determines which dimensions and cross-couplings must be supported.

\begin{table}[t]
\centering
\caption{Machine-level fidelity dimensions and representative validation evidence.}
\label{tab:fidelity}
\scriptsize
\begin{tabularx}{\textwidth}{>{\raggedright\arraybackslash}p{0.17\textwidth}
                                >{\raggedright\arraybackslash}p{0.24\textwidth}
                                >{\raggedright\arraybackslash}p{0.27\textwidth}
                                >{\raggedright\arraybackslash}X}
\toprule
\textbf{Dimension} & \textbf{Primary observables} & \textbf{Representative evidence} & \textbf{Decision relevance} \\
\midrule
Kinematic & Position, velocity, path timing, coordinate transforms & Path and contour error, delay, registration error, tolerance coverage, function-level discrepancy tests & Visualization, monitoring, trajectory planning, geometric consistency \\
Electromechanical & Commands, pulses, current, voltage, actuator response & Command-to-actuation residuals, phase and gain error, RMS error, transient response, spectral peak and energy discrepancy & Controller emulation, fault localization, drive-side anomaly detection \\
Structural-dynamic & Acceleration, vibration, compliance, resonances & Frequency-response error, modal correlation, spectral distance, transient-response agreement & Vibration-aware planning, anomaly reasoning, disturbance propagation \\
Process--machine interaction & Forces, spindle load, energy, thermal or acoustic response, part quality & Load and quality prediction error, cross-modal consistency, condition-dependent uncertainty & Process optimization, quality assurance, risk-aware adaptation \\
\bottomrule
\end{tabularx}
\end{table}

Kinematic fidelity concerns coordinate relationships, trajectory realization, timing, and tool-center-point motion. Electromechanical fidelity concerns the translation from commands to actuation, including motor current and voltage, pulses, drive behavior, and transmission effects. Structural-dynamic fidelity concerns compliance, vibration, resonances, and transient behavior. Process--machine interaction fidelity captures how machine and process coupling appears in forces, energy, vibration, tool condition, and part quality. Agreement at one level does not establish agreement at the others.

\subsection{Kinematic metrics, alignment, and traceability}

For paired physical and digital planar position samples in a common coordinate frame, let
\begin{equation}
e_i =
\left\|
\widehat{\mathbf{p}}(t_i)-\mathbf{p}(t_i)
\right\|_2
\label{eq:point-error}
\end{equation}
denote pointwise kinematic error. Two complementary summaries are
\begin{align}
\mathrm{RMSE}
&=
\sqrt{\frac{1}{N}\sum_{i=1}^{N}e_i^2},
\label{eq:rmse}\\
C_{\delta}
&=
\frac{100}{N}
\sum_{i=1}^{N}
\mathbb{I}\!\left(e_i\leq\delta\right),
\label{eq:coverage}
\end{align}
where \(C_{\delta}\) is the percentage of samples within tolerance \(\delta\). RMSE is sensitive to large deviations, whereas \(C_{\delta}\) measures threshold compliance; the two metrics can therefore rank trajectories differently.

Time synchronization, spatial registration, resampling, and offset correction can materially change apparent fidelity. These operations must be documented as part of the validation procedure. In particular, feedback correction that updates the DT state should be reported separately from post hoc validation calibration. Results should be reported before and after nuisance alignment when the intended claim depends on intrinsic model timing or absolute position.

\subsection{Modified FMMT for steady-state kinematic validation}

Traditional aggregate metrics can conceal localized or structured discrepancies. Li \emph{et al.} proposed the Fourier Maximum Modulus Test (FMMT) for global and subdomain hypothesis testing of a fully specified computer model against noisy physical observations \cite{li2026fmmt}. Their formulation considers
\begin{equation}
y_i=f(x_i)+e_i,\qquad
H_0:f(x)=y^s(x)\;\;\forall x\in\Omega,
\label{eq:fmmt-null}
\end{equation}
where \(f\) is the physical response function and \(y^s\) is the computer-model response. FMMT first estimates \(f\) by kernel ridge regression (KRR),
\begin{equation}
\hat{f}_n =
\arg\min_{v\in\mathcal{H}}
\left[
\frac{1}{n}\sum_{i=1}^{n}\{y_i-v(x_i)\}^2
+\lambda_n\|v\|_{\mathcal{H}}^2
\right],
\label{eq:krr}
\end{equation}
and computes weighted generalized Fourier coefficients of the estimated discrepancy,
\begin{equation}
\hat{s}^{(j)}_n
=
\int_{\Omega}
\{\hat{f}_n(x)-y^s(x)\}
\sqrt{\hat{p}_n(x)}\,h_j(x)\,dx.
\label{eq:fmmt-coeff}
\end{equation}
Here, \(\hat{p}_n\) is an estimate of the physical-input density and \(h_j\) is an orthonormal Fourier basis. The truncated maximum-modulus statistic is
\begin{equation}
T =
\frac{\sqrt{n}}{\hat{\sigma}_n}
\max_{j:k_j\leq k_{\max}}
\left|\rho_j\hat{s}^{(j)}_n\right|,
\qquad
\rho_j=\{\log(k_j+2)\}^{-\ell},\;\ell>1/2.
\label{eq:fmmt-stat}
\end{equation}
The asymptotic null distribution yields a closed-form \(p\)-value, and multiple subdomain tests may be adjusted using a family-wise error procedure.

For the present application, the method is modified as follows. The input is normalized progress \(u\in[0,1]\) within a declared steady-motion interval, the physical response is machine axis position, and \(y^s(u)\) is either the nominal or feedback-corrected DT trajectory. A Mat\'ern-kernel KRR is fitted to the machine position, the progress density is estimated with boundary-corrected kernel density estimation, and global and steady-subdomain statistics are computed. A small constant lag and DC position offset are treated as nuisance validation-calibration parameters and are applied only to the corrected comparison. Holm adjustment is used for the reported global and subdomain \(p\)-values.

This application is diagnostic rather than a new FMMT theory. The original asymptotic results assume independent inputs and errors, whereas densely sampled trajectory records are serially dependent. In addition, estimating alignment and evaluating the test on the same run can reduce apparent discrepancy. Consequently, the reported \(p\)-values should be interpreted as an initial function-level comparison for the selected run and interval, not as a general equivalence certificate. Dependence-aware variance estimation, block resampling, and separate calibration and validation runs are needed for a stronger inferential claim.

\subsection{Electrical-current comparison}

For measured phase currents \(i_A(t)\) and \(i_B(t)\), the combined two-phase RMS signal is
\begin{equation}
i_{\mathrm{RMS}}(t)
=
\sqrt{\frac{i_A^2(t)+i_B^2(t)}{2}}.
\label{eq:two-phase-rms}
\end{equation}
Current evidence is evaluated through (i) short-window phase-current waveforms, (ii) mean and variation of \(i_{\mathrm{RMS}}\) during steady operation, and (iii) Welch PSD estimates. The present frequency-domain comparison asks whether the physical and virtual current signals place dominant energy near the expected electrical excitation frequency and its salient harmonics. Matching peak locations is useful evidence of periodic-content fidelity, but it does not imply agreement in amplitude, phase, waveform morphology, transient response, or total spectral energy.

\subsection{VVUQ, lifecycle credibility, and security-aware tasks}

The four fidelity dimensions should be embedded in a broader VVUQ process \cite{oberkampf2010,shao2023credibility,nasem2024}. Verification addresses whether software, numerical methods, and data transformations are implemented correctly. Validation addresses agreement with the physical counterpart for the intended use. Uncertainty quantification characterizes measurement uncertainty, parameter uncertainty, model-form discrepancy, extrapolation risk, and uncertainty propagation into decisions. Credibility must be maintained over time because machines drift, sensors degrade, controllers and software change, tooling wears, and process conditions evolve.

A connected machine-tool DT may additionally require tests of command, controller, actuation, and sensing anomalies; discrimination among benign variability, faults, and adversarial behavior; robustness to timing and calibration perturbations; and the utility and safety of mitigation or recovery strategies. Nominal kinematic or current agreement does not establish these security claims.

\section{Validation Results and Current Credibility Envelope}

\subsection{Aggregate kinematic fidelity}

\begin{figure}[H]
    \centering
    \includegraphics[width=0.99\textwidth]{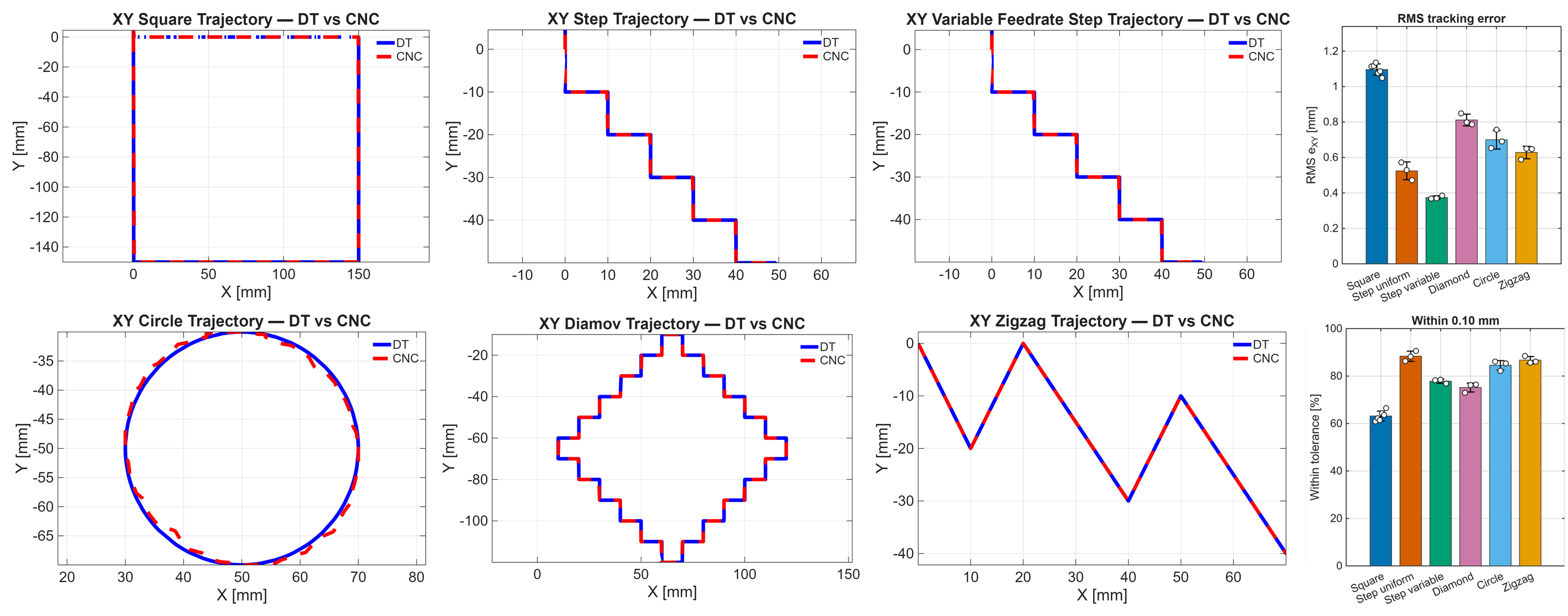}
    \caption{Kinematic validation across square, uniform-step, variable-feedrate-step, circle, diamond, and zigzag trajectories. Individual markers show run-level results; bars summarize the repeated-run central tendency and variability.}
    \label{fig:kinematic-updated}
\end{figure}

Figure~\ref{fig:kinematic-updated} summarizes the comparison across six trajectory families. The DT reproduces the overall path topology, but the magnitude of end-to-end error remains trajectory dependent. The square path has the largest mean planar RMS error, while the variable-feedrate step has the smallest. The uniform-step, circle, and zigzag trajectories provide the largest fractions of samples within \(0.10\)~mm.

\begin{table}[H]
\centering
\caption{Mean kinematic metrics for the MR-1 case study, rounded from the repeated-run summary shown in Fig.~\ref{fig:kinematic-updated}.}
\label{tab:kinematic}
\scriptsize
\begin{tabular}{lcc}
\toprule
\textbf{Path} & \(\mathbf{RMS}\;e_{XY}\) \textbf{(mm)} & \textbf{Within 0.10 mm (\%)} \\
\midrule
Square & 1.10 & 63.0 \\
Uniform step & 0.52 & 88.3 \\
Variable-feedrate step & 0.37 & 77.8 \\
Diamond & 0.81 & 75.2 \\
Circle & 0.70 & 84.4 \\
Zigzag & 0.63 & 86.6 \\
\bottomrule
\end{tabular}
\end{table}

Table~\ref{tab:kinematic} reports the trajectory-level means corresponding to Fig.~\ref{fig:kinematic-updated}. The metric rankings are not identical: the variable-feedrate step has the lowest RMS error, but its \(0.10\)-mm coverage is lower than that of the uniform step, circle, and zigzag. This difference indicates that the error distributions, not only their second moments, vary across trajectories. Cornering, curvature, direction reversal, and feed changes expose timing, interpolation, registration, and unmodeled dynamic effects that are less visible in simple steady segments.

\subsection{Modified FMMT result for kinematic synchronization}

\begin{figure}[H]
    \centering
    \includegraphics[width=0.90\textwidth]{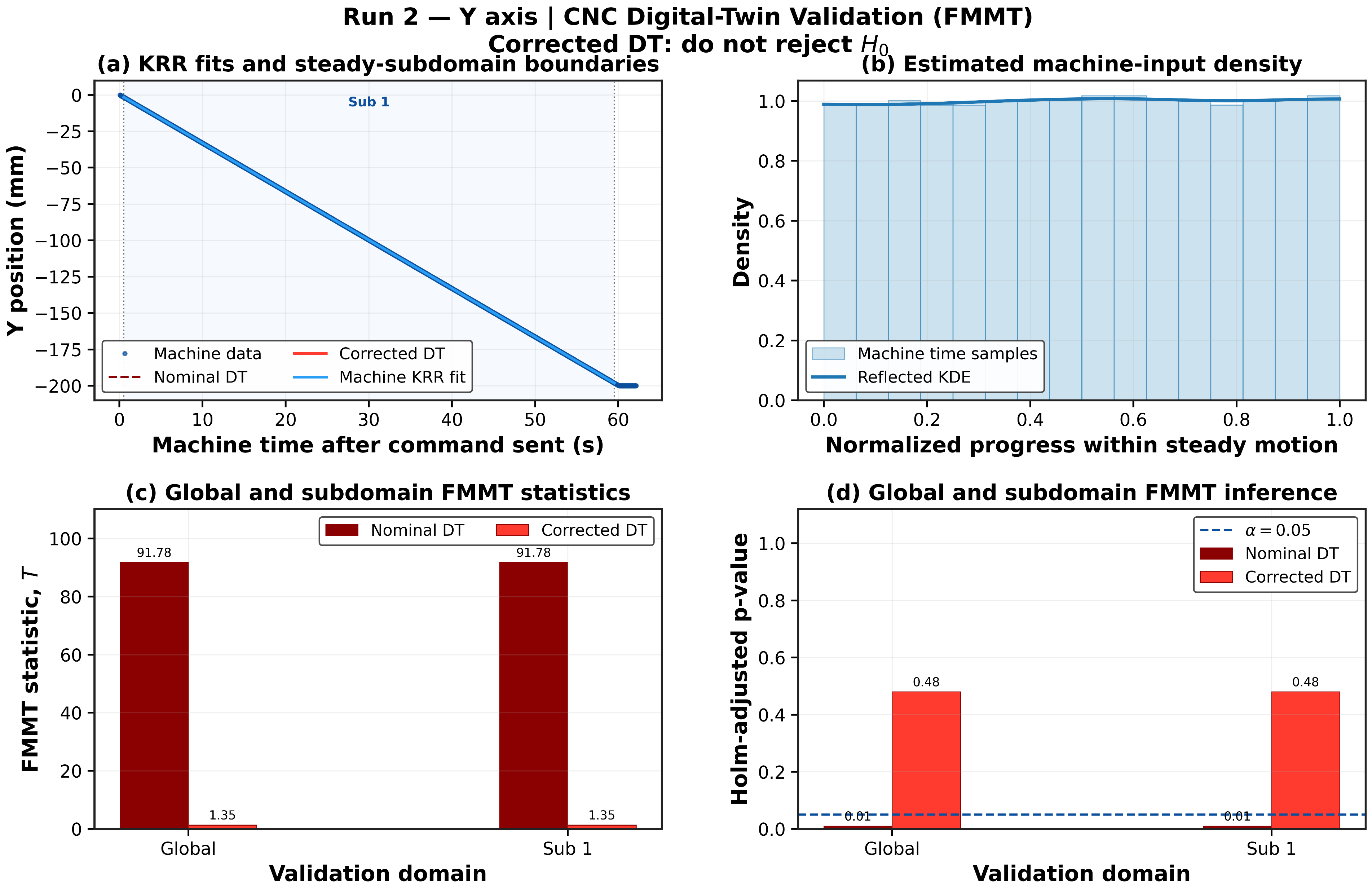}
    \caption{Modified FMMT comparison for the Run~2 \(Y\)-axis steady-motion interval. The nominal DT is rejected, whereas the feedback-corrected and nuisance-aligned DT is not rejected for the selected global and steady subdomain tests.}
    \label{fig:mfmm}
\end{figure}

Figure~\ref{fig:mfmm} reports the modified FMMT demonstration for the steady portion of Run~2 on the \(Y\) axis. For the nominal DT, the global statistic is \(T=91.78\) and the Holm-adjusted \(p\)-value is \(0.01\), so the null hypothesis of no detectable function-level discrepancy is rejected at \(\alpha=0.05\). After \(\alpha\)--\(\beta\)--\(\gamma\) feedback correction and small nuisance time/DC alignment, the statistic decreases to \(T=1.35\) and the Holm-adjusted \(p\)-value increases to \(0.48\); the null hypothesis is therefore not rejected for this run and steady interval.

The appropriate conclusion is not that the corrected DT has been proven equivalent to the machine. Rather, no discrepancy is detected by this test under the selected preprocessing, basis truncation, run, axis, and steady-state interval. The large reduction in \(T\) demonstrates that physical-to-virtual feedback materially improves synchronization. The result also shows why feedback correction and validation calibration must be separately documented: both can reduce discrepancy, but only the former is an operational DT update mechanism.

\subsection{Electrical-current fidelity}

\begin{figure}[H]
    \centering
    \includegraphics[width=0.99\textwidth]{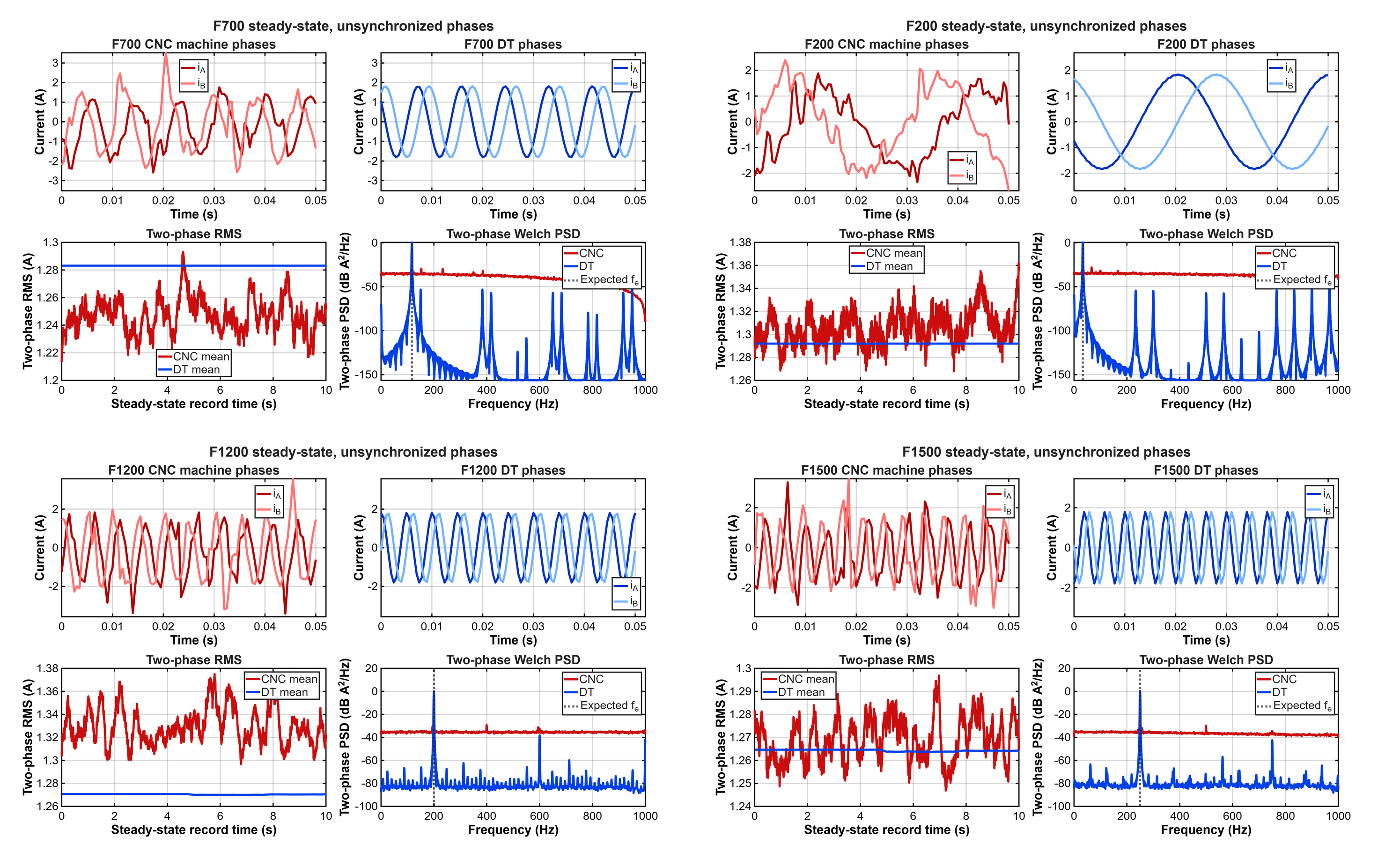}
    \caption{Two-phase motor-current comparison at F700, F200, F1200, and F1500. Each panel shows physical and DT phase currents, two-phase RMS behavior, and Welch PSD. Dominant frequency locations align in several cases, while waveform and amplitude discrepancies remain.}
    \label{fig:current-validation}
\end{figure}

Figure~\ref{fig:current-validation} compares physical and DT phase currents at F200, F700, F1200, and F1500. At each feed setting, the expected electrical-frequency location is represented in the PSD plots, and one to three dominant physical and digital peaks are co-located or closely aligned in frequency. This provides initial evidence that the electrical model captures the principal periodic content and its feed-dependent shift.

The time-domain evidence is less favorable than the peak-location comparison. The physical currents contain distortion, amplitude modulation, noise, and phase behavior that are absent from the comparatively idealized DT waveforms. The two-phase RMS levels also differ, and the PSD amplitudes and broadband floors are not matched. A likely major contributor is that the present electrical DT represents the motion-induced current component but does not yet include the measured idle-condition baseline and its broadband content. Because this baseline contributes nonzero waveform amplitude and a broadband spectral floor even without commanded motion, characterizing it under the same acquisition settings and incorporating it into the DT is expected to correct much of the baseline, amplitude, waveform-morphology, and spectral-floor mismatch. The improvement must still be quantified on held-out operating conditions. Accordingly, the current results support \emph{partial frequency-domain electrical fidelity}, not complete electromechanical equivalence. Controller dynamics, driver nonlinearities, motor loading, transmission behavior, and synchronized phase comparison remain to be validated.

\subsection{Unvalidated layers and current credibility envelope}

Structural-dynamic fidelity is not quantitatively evaluated in the present results. Process--machine interaction fidelity is also outside the current study because the reported trajectories and current tests do not include a validated process-engagement model or paired force, material-removal, and part-quality predictions. Table~\ref{tab:credibility-envelope} consolidates the evidence actually available for each fidelity dimension and intended use, the interpretation supported by that evidence, and the experiments required to extend the claim boundary.

\begin{table}[H]
\centering
\caption{Current credibility envelope of the MR-1 implementation supported by the reported results.}
\label{tab:credibility-envelope}
\scriptsize
\begin{tabularx}{\textwidth}{>{\raggedright\arraybackslash}p{0.18\textwidth}
                                >{\raggedright\arraybackslash}p{0.23\textwidth}
                                >{\raggedright\arraybackslash}p{0.25\textwidth}
                                >{\raggedright\arraybackslash}X}
\toprule
\textbf{Dimension or use} & \textbf{Current evidence} & \textbf{Supported interpretation} & \textbf{Evidence still required} \\
\midrule
Kinematic fidelity & Six repeated trajectory families; RMSE and tolerance coverage; one steady-run modified FMMT demonstration & Offline trajectory comparison; evidence that feedback updating improves steady-state synchronization & Independent holdout runs, dependence-aware FMMT, alignment sensitivity, transient and multi-axis subdomains, wider operating envelope \\
Electrical-current fidelity & Phase currents, two-phase RMS, and Welch PSD at four feed settings & Partial frequency-domain plausibility; principal periodic content is represented & Synchronized phase and amplitude metrics, driver/motor calibration, transient tests, load variation, uncertainty and acceptance limits \\
Structural-dynamic fidelity & Vibration-sensing infrastructure only & Measurement readiness & Modal and spectral validation across trajectories, speeds, loads, and disturbances \\
Process interaction & Conceptual scope only & No validated claim & Process-engaged experiments, forces, material removal, quality prediction, and uncertainty characterization \\
Cybersecurity & Architecture and proposed use case & No attack-detection or mitigation claim & Explicit threat models, attacks and benign variability, detection performance, robustness, and safe recovery evidence \\
Adaptive G-code & Proposed decision pathway & No advisory or closed-loop claim & Predictive validity, uncertainty-aware optimization, constraints, and physical safety testing \\
\bottomrule
\end{tabularx}
\end{table}

As Table~\ref{tab:credibility-envelope} shows, quantitative evidence is currently concentrated in kinematic behavior and motor-current frequency content. The remaining rows define explicit claim boundaries rather than implied capabilities, preventing nominal trajectory agreement from being extended to structural, process, cybersecurity, or adaptive-control uses without additional experiments.

\section{Discussion}

\subsection{Feedback updating and validation calibration are not interchangeable}

The \(\alpha\)--\(\beta\)--\(\gamma\) correction uses machine feedback to update the DT state and is therefore part of the operational physical-to-virtual flow. A constant time shift or DC offset estimated for comparison is a validation-calibration operation. Both may improve agreement, but they support different claims. Nominal, feedback-corrected, and validation-aligned results should therefore be reported separately, together with a statement of which parameters remain active during subsequent operation.

\subsection{Function-level testing complements, but does not replace, engineering metrics}

The modified FMMT result adds information that RMSE and tolerance coverage cannot provide: it tests whether structured discrepancy is detectable over a function domain. It is especially useful when a low aggregate error hides a localized or oscillatory mismatch. Conversely, a non-rejection does not establish engineering tolerance compliance, causal correctness, or equivalence. The strongest credibility argument therefore combines function-level inference with interpretable engineering metrics and declared acceptance thresholds.

The present FMMT application also has methodological limitations. Time-series dependence violates the independent-sample setting used in the current asymptotic theory, and tuning or alignment on the evaluated record can make the test optimistic. Future work should use separate calibration and validation runs, block or dependence-aware resampling, multiple axes and trajectories, and predeclared steady and transient subdomains.

\subsection{Electrical validation is presently spectral, not complete}

The current comparison demonstrates that the DT tracks the principal feed-dependent electrical frequencies, but the physical current waveforms contain baseline, nonlinear, and broadband features not represented by the idealized model. Because a nonzero idle-current component is present even without commanded motion, the first refinement should characterize its distribution and spectrum and incorporate that measured baseline into the electrical DT. This addition is expected to correct much of the baseline, amplitude, waveform-morphology, and broadband-floor mismatch before the remaining discrepancy is attributed to motion-dependent motor or driver dynamics. This gap matters for controller emulation, fault localization, and cybersecurity because amplitude, distortion, sidebands, and transients may carry the discriminative information. Subsequent electromechanical validation should quantify peak-frequency error, PSD distance, phase error, RMS bias, transient settling, and sensitivity to load and microstepping conditions.

\subsection{Cybersecurity claims require separate threat-model evidence}

A DT connected to a manufacturing machine enlarges both the decision capability and the attack surface. Security claims must specify what is attacked, which signals are trusted, what benign variability is expected, and what physical consequence matters. Neither nominal trajectory agreement nor nominal current-frequency agreement establishes attack representativeness. The DT, its data pipeline, its estimator, and its decision channel should all be included in the threat model.

\subsection{Limitations}

The framework is intentionally general and the four dimensions are not exhaustive. Human factors, software assurance, interoperability, data governance, and organizational decision processes may also be critical. The reported kinematic summary is limited to one platform and six trajectory families. The modified FMMT demonstration is limited to a single run, axis, and steady-motion interval and uses serially dependent data with nuisance alignment. The electrical study compares current only, without synchronized command-to-current transfer functions or mechanical-load validation. Structural-dynamic, process-engaged, cyberattack, and adaptive-control experiments remain outside the present evidence base.

\section{Conclusion}

This paper presented a formal architecture, derivation pathway, and purpose-dependent validation framework for digital twins of manufacturing machine tools. It distinguished DTs from simulations, digital emulators, and digital shadows; represented the DT as an integrated cyber-physical system of sensing, synchronization, heterogeneous virtual models, uncertainty, decision functions, and intended-use-specific evidence; and organized machine-level validation into kinematic, electromechanical, structural-dynamic, and process--machine interaction dimensions.

The MR-1 case study provides two levels of current evidence. First, comparisons across six planar trajectories yield mean RMS errors of approximately \(0.37\)--\(1.10\)~mm and \(63\%\)--\(88\%\) within-\(0.10\)-mm coverage. An application-specific modified FMMT further shows that the nominal DT is rejected for a selected steady \(Y\)-axis interval, whereas the feedback-corrected and nuisance-aligned DT is not rejected. Second, two-phase current comparisons at four feed settings show that the DT reproduces several dominant spectral-frequency locations. Current amplitudes, waveform morphology, and broadband content remain mismatched, likely in part because the model does not yet include the measured idle-condition current baseline; incorporating and validating that baseline is the immediate next refinement of the electrical DT.

Accordingly, the present credibility envelope supports offline kinematic analysis, progressive synchronization assessment, and partial frequency-domain electrical validation. It does not yet support structural-dynamic, process-prediction, cybersecurity-detection, or adaptive-control claims. Future work should use independent calibration and validation runs, dependence-aware function-level inference, synchronized current and command measurements, load-dependent electromechanical tests, structural and process-engaged experiments, and explicit security and safety evaluation.


\end{document}